\documentclass{lmcs}

\usepackage{booktabs}
\usepackage{graphicx}
\usepackage{multirow}
\usepackage{tabularx}
\usepackage{amsmath,amssymb}
\usepackage{tikz}
\usetikzlibrary{positioning,arrows.meta,shapes.geometric,fit,calc}
\usepackage{listings}

\begin{document} 
\title[AES Secured Off-chain Storage]{An AES based Secured Off-chain Storage Layer for Three Tier IoT Framework}

\author[S.~A.~Laskar]{Sahar Ali Laskar\lmcsorcid{0009-0003-1168-9034}}[a]

\author[J.~K.~M.~S.~Uz~Zaman]{J K M Sadique Uz Zaman \lmcsorcid{0000-0001-8920-3266}}[b]

\address {Department of Computer Science \& Technology, University of North Bengal, Siliguri, West Bengal, India}
\email{saharlaskar1991@gmail.com , jkmsadique@gmail.com}

 
\maketitle
\begin{abstract}
The three-tiered IoT-blockchain structure of Laskar et al. is able to effectively isolate the Tier 1 constrained sensing devices, the Tier 2 gateway/validator nodes that have the PBFT consensus, and the Tier 3 off-chain payload storage. The sensor payloads stored at Tier 3 are vulnerable to confidentiality breaches because they are in plaintext, whereas the commitment for each transaction is stored in SHA-256. The sensor payloads at Tier 3 are in plaintext, while the commitment for each transaction is stored inside SHA-256, which leads to a significant confidentiality vulnerability. To fill this gap, this paper proposes to add Advanced Encryption Standard (AES) encryption for Tier 3 storage, which is AES-128/256 encryption of data in CTR or GCM mode. Encrypted payloads are stored on the off-chain with the AES keys managed by the device's existing public-key infrastructure. The simulation methodology builds upon the previous's ns-3 and Contiki-NG/Cooja approach and simulates the AES cryptographic overhead for different combinations of cryptographic algorithms, different network sizes and different payload sizes. Based on key findings, AES-128 is an overhead of around $1.7-2.2\%$ for typical IoT payloads, whereas AES-256 has an overhead of about $2.0-2.5\%$ for typical IoT payloads, both measurements are considered acceptable for Class 1 and Class 2 constrained devices. Overhead is relatively low and storage growth is limited. This integration is the third piece of the security triad, complementing the other two components in this series: confidentiality and integrity, which are already covered and discussed, and authenticity, which was discussed and provided.
\end{abstract}

\section{Introduction}
\label{sec:intro}

The Internet of Things (IoT) is now becoming pervasive in various critical areas such as healthcare monitoring, industrial automation, smart agriculture, and transportation, where the sensitivity of data is a key concern. Laskar et al.~\cite{Laskar2024ThreeTier} had introduced the concept of three-tiered architecture which strategically assigns computational load to the heterogeneous components of the IoT. Tier 1 are resource constrained sensing devices that are classified as Class 1 and Class 2 devices under RFC 7228~\cite{RFC7228}. Tier 2 is comprised of gateway and validator nodes for PBFT consensus, maintenance of the blockchain and intrusion detection. Tier 3 -- Off-chain storage for Sensor Payloads via Content Identifiers in on-chain transactions. The architecture is similar to previously proposed architectures by Dorri et al.~\cite{Dorri2017} and by Novo~\cite{Novo2018} for optimized architectures for the IoT and distributed architectures without central authorities to authorize users, respectively. Fern\'andez-Caram\'es and Fraga-Lamas~\cite{Fernandez2018} did a field survey and found the following challenges: resource consumption, scalability, privacy, interoperability, and consensus.

The successors' architecture was able to solve integrity and authenticity, using the hash commitments in the SHA-256 hash function~\cite{SHA256} and the signatures in the public-key cryptography, with the Ed25519 elliptic curve, and RSA-2048. An original work will, however, record evidence of a device's reporting, but will never be able to determine if the physical phenomenon was measured accurately, as this is specifically stated in the original work. More seriously, the payloads stored at Tier 3 are still in plaintext, resulting in a significant confidentiality problem. If an adversary gains access to Tier 3 storage, through cloud infrastructure compromise, insider, or storage node compromise, they would be able to access the sensitive sensor data on the blockchain despite the blockchain's integrity guarantees.

The information typically captured by IoT sensors is often sensitive in nature and needs to be kept confidential. A healthcare monitoring device sends out patient vital signs, an industrial sensor records a proprietary manufacturing process, and a smart home device records personal activity patterns. The confidentiality element is not just desirable, it's sometimes required by law. There is a significant lack of security at Tier 3, particularly given the comprehensive security measures in place at that other tier. This is a gap in the otherwise comprehensive security framework. Confidentiality has been identified as an important requirement together with integrity, authentication, access control, privacy and trust in existing surveys on IoT security~\cite{Sicari2015,Frustaci2018,Alaba2017}. According to Sicari et al.~\cite{Sicari2015} these requirements are closely intertwined; if there were no integrity, there would be no confidentiality; if there were no confidentiality, there would be no integrity. Frustaci et al.~\cite{Frustaci2018} also attributed the drawbacks to the heterogeneity of IoT devices and restricted implementation environment.

The idea presented in this paper is to apply Advanced Encryption Standard encryption~\cite{NIST_AES} as a security layer on top of Tier 3 off-chain storage. The encryption flow involves Tier 1 encrypting raw sensor data with an AES key derived from the device; Tier 1 computing the integrity commitment as a SHA-256 of the encrypted payload; Tier 3 storing the encrypted payload with a CID without decrypting capability; and Tier 2 retrieving encrypted payload, unwrapping the AES key, decrypting, verifying the integrity commitment, and validating the content. The key management is based on the existing PKC infrastructure defined in the previous paper. The gateway's public key wraps the AES key of the device with RSA-2048~\cite{RSA2048} or ECIES~\cite{ECIES} for Ed25519/ECDSA, so that only authorized Tier 2 nodes can decrypt the payload. After the NIST guidance in SP 800-57~\cite{NIST_SP800_57} alternative key management techniques such as key derivation from device secrets using the HKDF algorithm and key escrow services are evaluated.

The research questions that should be answered are: (1) How to make AES encryption compatible with the existing integrity and authentication mechanisms and be incorporated in Tier 3 off-chain storage layer? (2) What are the extra latency, energy and computational cost for AES-128 compared to AES-256 deployment for devices with limited resources? What is the effect of the encrypted payload on the transaction flow and PBFT consensus time? (4) Which management scheme is most effective in providing security while being feasible for Class 1 and Class 2 devices?

One contribution is the new addition of AES encryption to Tier 3, adding the completeness of the security triad with regard to confidentiality. (2) AES-128 vs AES-256 comparison in a constrained IoT situation. (3) Extended simulation methodology with AES overhead in the ns-3~\cite{ns3} and Contiki-NG/Cooja~\cite{ContikiNG,Cooja} framework and cross validation with OMNeT++/INET~\cite{OMNeT,INET}. (4) A key management framework that suggests and tests key wrapping with PKC and derivation of keys via HKDF, and key escrow techniques. (5) An updated security analysis that will include a thorough threat description and formal security analysis for confidentiality, integrity, authenticity and freshness.

The rest of this paper is structured as follows. The related work is presented in Section~\ref{sec:related}. The proposed architecture is given in section~\ref{sec:arch}. The methodology for implementing the solution is described in Section~\ref{sec:method}. Results and discussion are provided in Section~\ref{sec:results}. A detailed security analysis is included in Section~\ref{sec:security}. The implications of the research and some limitations are covered in Section~\ref{sec:implications}: Research implications and limitations. Section~\ref{sec:future} presents scope of future work and Section~\ref{sec:conclusion} concludes the paper.

\section{Related Work}
\label{sec:related}

In the previous paper~\cite{Laskar2024ThreeTier} the authors Laskar et al.\ suggested a 3-tiered architecture that partitions the computational load between the heterogeneous IoT components. This design pattern was born out of the realization that constrained devices, such as those in Classes 1 and 2 (which typically have $10\mathrm{KiB}$ of RAM and $100\mathrm{KiB}$ of code space, and $50\mathrm{KiB}$ of RAM and $250\mathrm{KiB}$ of code space, respectively~\cite{RFC7228}), are unable to maintain a complete copy of the blockchain or join consensus protocols. Fern\'andez-Caram\'es and Fraga-Lamas~\cite{Fernandez2018} did a thorough survey of the area and highlighted as major challenges resource consumption, scalability, privacy, interoperability, and consensus. In Bitcoin Nakamoto design~\cite{Nakamoto2008} it was assumed that everyone has a lot of resources, which is not true for the IoT scenario.

Tier 1 devices collect sensor data, the light processing, transaction construction and the cryptographic signing. Only keep a window of the latest block headers in the devices; use Merkle proofs~\cite{Laskar2024ThreeTier} to check whether transactions are included or not. Tier 2 nodes are responsible for more heavy-duty tasks such as transaction validation, signature verification, payload integrity checking, PBFT consensus~\cite{Castro1999}, blockchain maintenance and intrusion detection. The PBFT consensus protocol needs at least $2\mathrm{f} + 1$ validators, with f being the highest number of Byzantine faults~\cite{Castro1999}. Tier 3 stores sensor payloads off-chain, with CIDs referenced in on-chain transactions in a model similar to the content-addressing used in IPFS~\cite{Benet2014IPFS}.

The transaction flow is as follows: The device fetches the sensor data, calculates the hash of the payload using SHA-256, creates a transaction with device ID, monotonic counter, timestamp, payload hash, CID and metadata, signs the transaction with the device private key, sends it to Tier 2, Tier 2 validates the signature, fetches the payload from Tier 3, verifies its integrity using SHA-256, adds it to the mempool, reaches PBFT consensus, and returns the transaction with a Merkle proof to Tier 1. Most importantly, Tier 3 stores payloads in plaintext. The previous paper admits that blockchain offers integrity and auditability, but not confidentiality~\cite{Laskar2024ThreeTier}. This paper aims to fill that gap.

\subsection{Integrity versus Confidentiality in IoT-Blockchain Systems}
\label{sec:related-integrity}

While in security engineering integrity and confidentiality are distinct concepts, it is hard to see this separation in IoT-blockchain literature. Confidentiality is about not sharing data with others without permission and integrity is about making sure that no one alters data. However, the hash of a plaintext payload does not give information about confidentiality---the plaintext can be read by anyone with storing capability, although SHA-256 gives information about integrity through collision-resistant hashing~\cite{SHA256}. A lightweight blockchain for the IoT was proposed by Dorri et al.~\cite{Dorri2017} which focused on integrity and authentication without considering payload encryption. Novo~\cite{Novo2018} also emphasized distributed access control, but this time, it was the integrity and authorization that were at stake, not confidentiality. Fern\'andez-Caram\'es and Fraga-Lamas~\cite{Fernandez2018} identified one of the challenges as privacy, but did not provide specific encryption solutions for off-chain storage.

However, where important information is involved, the transparency of blockchain becomes a burden. If healthcare records, personal identification or proprietary industrial data is stored on chain, it would be subject to everyone in the network. Off-chain storage reduces exposure on-chain but carries the risk of plaintext storage. The previous paper~\cite{Laskar2024ThreeTier} did the correct separation of payloads from the ledger, but failed to encrypt the off-chain part. Confidentiality is a fundamental need along with integrity, authentication, access control, privacy and trust as indicated by the existing surveys~\cite{Sicari2015,Frustaci2018,Alaba2017}.

\subsection{Encryption in Constrained IoT Environments}
\label{sec:related-encryption}

The standard for symmetric encryption is de facto AES, which is standardized by NIST~\cite{NIST_AES}. The algorithm operates on 128-bit blocks with key sizes of 128, 192, or 256 bits~\cite{NIST_AES}. AES-128 is generally considered safe for use with Class 1 devices due to its reduced computational requirements, but AES-256 is safer for Class 2 devices, and will counter quantum attacks~\cite{Bernstein2009}. Bogdanov et al.~\cite{Bogdanov2012} showed efficient lightweight implementations for 8-bit microcontroller, while Eisenbarth et al.~\cite{Eisenbarth2012} introduced a survey of lightweight cryptography implementations, with the aim of minimizing memory usage and energy consumption. For Class 2 devices, it is widely used ARM Cortex-M4 processors, Groß et al.~\cite{Gross2016} offered optimized implementations of the authenticated encryption.

There are built-in AES libraries in Contiki-NG~\cite{ContikiNG}. The Contiki AES implementation is 128-bit, and is in CBC mode, and has support for energy profiling via Energest~\cite{Energest}. We extend Contiki-NG's AES to include CTR and GCM modes for the proposed architecture. CTR mode is stream based, parallelizable and has no padding, which makes it suitable for constrained devices because of the low overhead~\cite{CTRmode}. GCM mode is a authenticated encryption mode using CTR mode plus GMAC for integrity in a single pass with an overhead of 16 bytes for the authentication tag~\cite{GCMmode}. GCM is standardized in NIST SP 800-38D~\cite{NIST_SP800_38D}. CTR is generally easier and simpler to use with IoT applications and can be parallelized while GCM is considered as a defense in depth solution that integrates encryption and authentication. GCM may be used to replace SHA-256 for integrity for payloads, while offering confidentiality, but trade-offs need to be considered when using GCM instead of SHA-256 for integrity.

AES-128 key expansion takes about 176 bytes of memory and AES-256 key expansion takes approximately 240 bytes~\cite{NIST_AES}. On ARM Cortex-M4, the energy consumption for encryption or decryption is around $0.1-0.5\mu \mathrm{J / byte}$ for AES-128 and 1.5 greater for AES-256~\cite{Gross2016}. The values are literature-calibrated and were used in the simulation model, but may differ from actual hardware measurements.

\subsection{Key Management for IoT Encryption}
\label{sec:related-keymgmt}

The most difficult part of implementing encryption in the IoT system is key management. The pre-shared key method is easy but scale limited. Public-key based key establishment can be used to use PKC keys to establish shared secret. Diffie and Hellman~\cite{Diffie1976} and Rivest et al.~\cite{Rivest1978} laid the groundwork for today's public-key cryptography with their work on public-key cryptography and RSA, respectively. The elliptic curve cryptographic scheme introduced by Koblitz~\cite{Koblitz1987} and Miller~\cite{Miller1986} offers the same security level with smaller keys. Gura et al.~\cite{Gura2004} have shown that ECC is practical compared to RSA for 8-bit CPUs. The ECDH key agreement can be used to obtain a shared AES key between the device and the gateway after NIST SP 800-56A~\cite{NIST_SP800_56A}. There are key derivation functions like HKDF~\cite{HKDF} which use hardware secrets to obtain AES keys, without using any extra key distribution.

Key wrapping is when the AES key is encrypted with the recipient's public key. The wrapped key for RSA-2048 is 256 bytes per the PKCS\#1 standard~\cite{RSA2048}. Wrapped key for ECDSA and Ed25519 is typically ECIES~\cite{ECIES} which has an overhead of around 64 bytes. The key wrapped can be attached to the transaction metadata or transmitted separately. Hutter and Schwabe showed efficient elliptic-curve primitives on 8-bit AVR microcontrollers~\cite{Hutter2011} and RFC 8032 is the standardisation of EdDSA~\cite{RFC8032}. Owens et al.~\cite{Owens2017} also demonstrated Ed25519 implementations on Cortex-M4 which are resistant to side-channel attacks. Key escrow provides a third trusted party and a single point of failure. NIST SP 800-57~\cite{NIST_SP800_57} offers detailed advice on various aspects of key management, such as key generation, distribution, storage, rotation, and key destruction. Key wrapping and cryptographic message syntax is specified by PKCS\#7~\cite{PKCS7}. The proposed structure is in line with these standards.

\subsection{Off-Chain Storage Security}
\label{sec:related-offchain}

Acquiring off-chain data is an open research topic. Private IPFS networks can impose security restrictions but content is unencrypted at rest unless purposefully encrypted before it is stored~\cite{Benet2014IPFS}. Distributed hash tables are content-addressable storage solutions, but cannot necessarily encrypt data, such as Kademlia~\cite{Maymounkov2002}. Client-side encryption~\cite{ClientSideEnc} is supported by cloud providers, where data is encrypted before it is uploaded, and the keys are controlled by the client. Decentralized storage systems like Filecoin~\cite{Filecoin} store data that is not encrypted (except for if the client encrypts it).

The previous paper~\cite{Laskar2024ThreeTier} was an abstraction of Tier 3 storage similar to IPFS/DHT. This paper adds another layer of abstraction to AES encryption: payloads are encrypted at Tier 1, stored as ciphertext at Tier 3, and decrypted at Tier 2. In tier 3, no plain text will ever be visible, thus improving the security. The pros and cons of on-chain security versus off-chain security are apparent: on-chain security is inefficient, and doesn't need to be on-chain; off-chain security is efficient, and depends on key management. The proposed architecture uses off-chain AES encryption with PKC-based key wrapping, achieving efficiency and security.

\subsection{Research Gap}
\label{sec:related-gap}

This paper will fill three gaps in the research. Firstly, the foregoing paper~\cite{Laskar2024ThreeTier} gives a good architecture with integrity and authenticity, but in the absence of confidentiality for Tier 3 storage. There is no existing work that combines AES encryption with the off-chain storage of a PBFT based~\cite{Castro1999} 3-tier IoT-blockchain framework that is authenticated via PKC. There are previous taxonomies of light-weight blockchain solutions~\cite{Taxonomy} that did not consider storage confidentiality. Secondly, the AES-in-IoT studies that have been conducted so far~\cite{Bogdanov2012,Eisenbarth2012,Gross2016} only consider the protection of communication rather than storage with blockchain-based integrity. AES encryption and SHA-256 commitments for off-chain storage are new. Third, the simulation methodology used in the previous paper (ns-3~\cite{ns3} and Contiki-NG/Cooja~\cite{ContikiNG,Cooja}) has not been extended to simulate AES overhead in the case of off-chain storage. This paper aims to address these gaps by proposing a complete off-chain secured storage layer using AES, a simulation for a longer period to evaluate the performance, and a security analysis on confidentiality, integrity, authenticity, and freshness.

\section{Proposed System Architecture}
\label{sec:arch}

The proposed architecture is an extension of the three tier architecture used in the previous research~\cite{Laskar2024ThreeTier} in which AES encryption/decryption is added at the device and at the gateway, with Tier 3 being the storage tier with no access to plaintext. This layout maintains the asymmetric responsibility distribution: Constrained devices have limited encryption capability, gateways decrypt and validate the ciphertext, and storage nodes are non-responsible for decryption. The new data flow is as below:

\medskip
\noindent\textbf{Tier 1 (Device):}
\begin{enumerate}
\item Sensor data acquisition
\item Preprocess data (filtering, calibration)
\item AES encryption of payload (using device-derived or pre-shared key)
\item Compute SHA-256 hash of encrypted payload
\item Construct transaction (device ID, counter, timestamp, encrypted payload hash, CID, wrapped AES key, metadata)
\item Sign transaction with device private key (Ed25519/ECDSA/RSA)
\item Transmit transaction to Tier 2
\item Store encrypted payload to Tier 3 (or send via Tier 2 relay)
\item Receive confirmation with Merkle proof
\item Verify transaction inclusion
\end{enumerate}

\medskip
\noindent\textbf{Tier 2 (Gateway/Validator):}
\begin{enumerate}
\item Receive transaction packet from Tier 1
\item Structural verification (format, canonical serialization)
\item Verify signature using device's public key
\item Retrieve encrypted payload from Tier 3 using CID
\item Unwrap AES key (decrypt with gateway's private key)
\item Decrypt payload using AES key
\item Verify SHA-256(encrypted payload) matches transaction's integrity commitment
\item Validate content (optional, e.g., range checks)
\item Add to mempool
\item PBFT consensus (PRE-PREPARE, PREPARE, COMMIT
\item Block commit
\item Send confirmation with Merkle proof to Tier 1
\end{enumerate}

\medskip
\noindent\textbf{Tier 3 (Off-Chain Storage):}
\begin{enumerate}
\item Receive encrypted payload from Tier 1
\item Store encrypted payload (no decryption)
\item Generate CID based on encrypted payload
\item Return CID to Tier 1
\item On Tier 2 request: retrieve encrypted payload, return to Tier 2
\end{enumerate}

Tier 1 receives data from sensors, preprocesses it, encrypts the payload with AES using a device generated or pre-shared key, calculates SHA-256 of the encrypted payload, creates a transaction with the encrypted payload hash, wrapped AES key and metadata, signs the transaction with the device private key, sends to Tier 2, and saves to Tier 3. The transaction is passed to Tier 2 which performs structural verification, verifies the signature, retrieves the encrypted payload from Tier 3 using the CID, unwraps the AES key, decrypts the payload, verifies the integrity commitment in the transaction is equal to the output of SHA-256 on the encrypted payload, adds the transaction to the mempool, reaches consensus using the PBFT protocol~\cite{Castro1999} and commits the block to Tier 3, sending confirmation with a merkle proof to Tier 1. Tier 3 stores the encrypted payload without decoding it, generates a CID based on the encrypted payload, sends the CID back to Tier 1, on Tier 2 request, retrieves and returns the encrypted payload.

The crucial thing to remember is that tier 3 never sees plaintext. If Tier 3 is compromised, the opponent still only gets the ciphertext. Only authorized Tier 2 nodes can decrypt the AES key since it is wrapped with the gateway's public key. This separation of concerns - encryption at edge, decoding at gateway, storage of encrypted data - is a form of defense in depth.

\subsection{Tier 1: IoT Device Thin Client with AES Encryption}
\label{sec:t1}

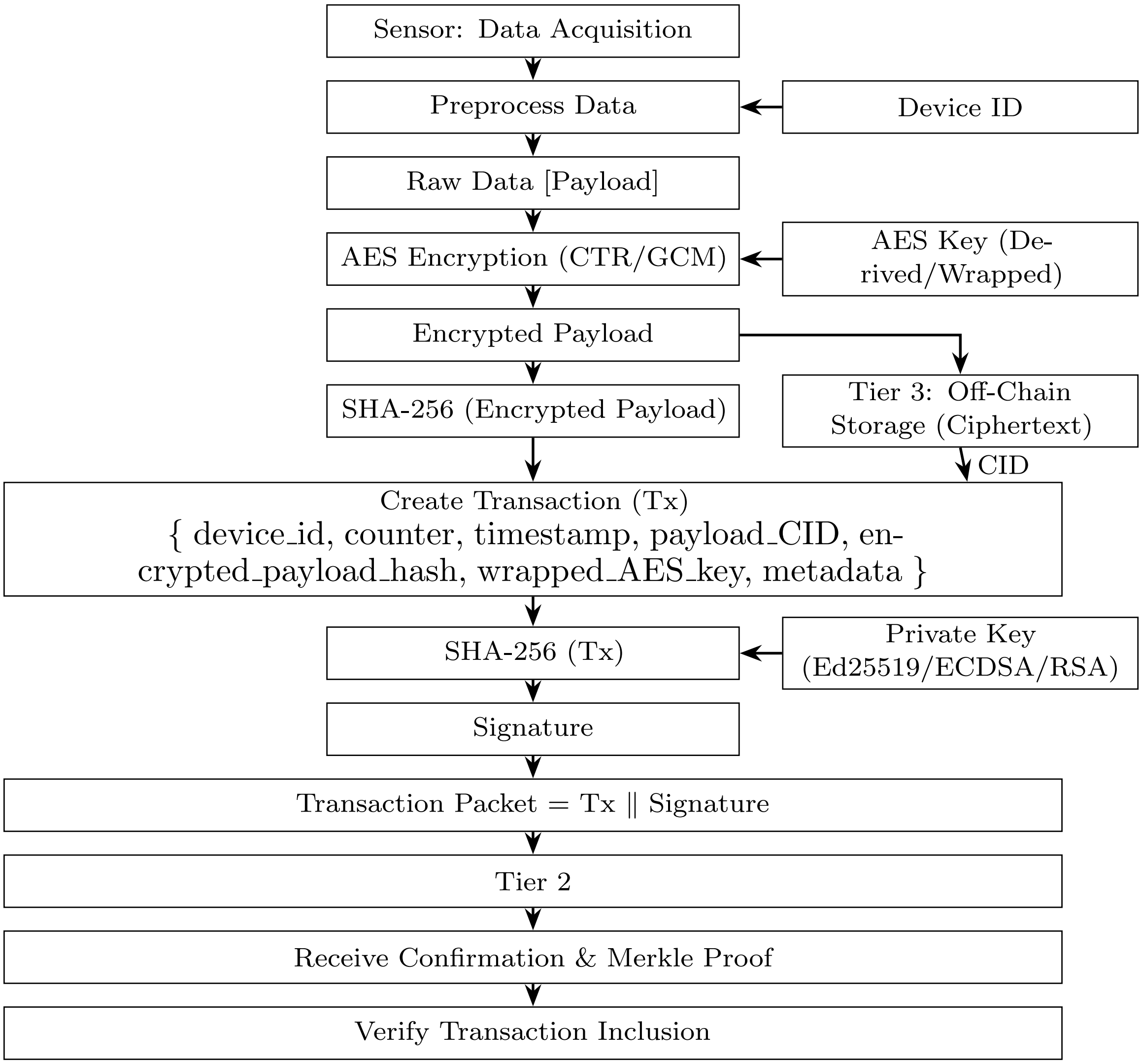
\begin{figure}[htbp]
\centering
\resizebox{\linewidth}{!}{%
\begin{tikzpicture}[
  font=\scriptsize,
  proc/.style={draw, rectangle, align=center, text width=4.2cm, minimum height=0.55cm, inner sep=2pt},
  wide/.style={draw, rectangle, align=center, text width=11.0cm, minimum height=0.55cm, inner sep=2pt},
  side/.style={draw, rectangle, align=center, text width=3.6cm, minimum height=0.55cm, inner sep=2pt},
  hdr/.style={draw, rectangle, align=center, text width=11.0cm, minimum height=0.5cm, font=\small\bfseries},
  arr/.style={-{Stealth}, thick}
]

\node[proc] (sensor) at (0,-0.85) {Sensor: Data Acquisition};
\node[proc] (pre)    at (0,-1.65) {Preprocess Data};
\node[proc] (raw)    at (0,-2.45) {Raw Data [Payload]};
\node[proc] (aes)    at (0,-3.25) {AES Encryption (CTR/GCM)};
\node[proc] (enc)    at (0,-4.05) {Encrypted Payload};
\node[proc] (shaenc) at (0,-4.85) {SHA-256 (Encrypted Payload)};

\node[wide, minimum height=0.9cm] (tx) at (0,-6.2) {Create Transaction (Tx)\\ \small \{ device\_id, counter, timestamp, payload\_CID, encrypted\_payload\_hash, wrapped\_AES\_key, metadata \}};

\node[proc] (shatx)  at (0,-7.4) {SHA-256 (Tx)};
\node[proc] (sig)    at (0,-8.2) {Signature};
\node[wide] (pkt)    at (0,-9.0) {Transaction Packet = Tx $\|$ Signature};
\node[wide] (t2)     at (0,-9.8) {Tier 2};
\node[wide] (conf)   at (0,-10.6) {Receive Confirmation \& Merkle Proof};
\node[wide] (verify) at (0,-11.4) {Verify Transaction Inclusion};

\node[side] (devid)  at (4.5,-1.65) {Device ID};
\node[side] (aeskey) at (4.5,-3.25) {AES Key (Derived/Wrapped)};
\node[side] (t3)     at (4.5,-4.85) {Tier 3: Off-Chain Storage (Ciphertext)};
\node[side] (priv)   at (4.5,-7.4)  {Private Key (Ed25519/ECDSA/RSA)};

\draw[arr] (sensor.south) -- (pre.north);
\draw[arr] (pre.south)    -- (raw.north);
\draw[arr] (raw.south)    -- (aes.north);
\draw[arr] (aes.south)    -- (enc.north);
\draw[arr] (enc.south)    -- (shaenc.north);
\draw[arr] (shaenc.south) -- (tx.north);
\draw[arr] (tx.south)     -- (shatx.north);
\draw[arr] (shatx.south)  -- (sig.north);
\draw[arr] (sig.south)    -- (pkt.north);
\draw[arr] (pkt.south)    -- (t2.north);
\draw[arr] (t2.south)     -- (conf.north);
\draw[arr] (conf.south)   -- (verify.north);

\draw[arr] (devid.west)  -- (pre.east);
\draw[arr] (aeskey.west) -- (aes.east);
\draw[arr] (enc.east) -| (t3.north);
\draw[arr] (priv.west)   -- (shatx.east);

\coordinate (txTopR) at ($(tx.north)!0.82!(tx.north east)$);
\draw[arr] (t3.south) -- (txTopR) node[midway, right, font=\scriptsize]{CID};
\end{tikzpicture}}
\caption{Tier 1 IoT Device Thin Client with AES Encryption}
\label{fig:tier1}
\end{figure}

Tier 1 devices are extended from the previous design~\cite{Laskar2024ThreeTier} to include AES encryption~\cite{NIST_AES} is illustrate in Figure~\ref{fig:tier1}. AES-128 with CTR mode~\cite{CTRmode} is recommended for Class 1 devices because of the small amount of memory it requires and its efficiency in computation. The AES context is about 200--300 bytes, which is within the Class 1 constraints~\cite{RFC7228}. Key derivation is performed using the private key stored on the device or a pre-shared master key to eliminate an extra storage requirement for the keys. AES-256 in GCM mode~\cite{GCMmode} is recommended for Class 2 devices when security and authenticated encryption is desired. Key derivation works as follows:

\begin{lstlisting}
AES_Key = HKDF-SHA256
( salt = device_id || counter,
    IKM = device_private_key,
    info = "AES-Encryption-Key",
    L = 16 or 32 bytes
)
\end{lstlisting}

AES key is derived from the device private key or a pre-shared secret and HKDF~\cite{HKDF} is used with a salt of concatenation of device ID, the private key input keying material of the device, and info string ``AES-Encryption-Key''. This way, a deterministic key is generated without extra key distribution and forwards security is achieved. If the gateway must decrypt then the AES key is wrapped with the public key of the gateway. For RSA-2048, the wrapped key is 256 bytes of data~\cite{RSA2048} and for ECDSA and Ed25519, ECIES~\cite{ECIES} is used, resulting in approximately 64 bytes of wrapped key data.

\subsection{Tier 2: Gateway and Validator with Decryption Capability}
\label{sec:t2}

\begin{figure}[htbp]
\centering
\resizebox{\linewidth}{!}{%
\begin{tikzpicture}[
  font=\scriptsize,
  proc/.style={draw, rectangle, align=center, text width=4.4cm, minimum height=0.55cm, inner sep=2pt},
  side/.style={draw, rectangle, align=center, text width=3.6cm, minimum height=0.55cm, inner sep=2pt},
  hdr/.style={draw, rectangle, align=center, text width=11.0cm, minimum height=0.5cm, font=\small\bfseries},
  dec/.style={draw, diamond, aspect=2.2, align=center, inner sep=1pt, text width=2.6cm, minimum height=1.1cm},
  rej/.style={draw, rectangle, align=center, text width=1.8cm, minimum height=0.5cm, inner sep=2pt},
  arr/.style={-{Stealth}, thick}
]

\node[proc] (rx)     at (0,-0.85) {Txn Packet from Tier 1};
\node[proc] (gw)     at (0,-1.70) {Gateway Interface};
\node[proc] (struct) at (0,-2.55) {Structural Verification};
\node[proc] (sigv)   at (0,-3.50) {Verify Signature (Ed25519/ECDSA/RSA)};
\node[dec]  (d1)     at (0,-4.75) {Valid Txn?};
\node[proc] (ret)    at (0,-5.95) {Retrieve Encrypted Payload from Tier 3 (using CID)};
\node[proc] (unwrap) at (0,-6.85) {Unwrap AES Key (Decrypt with Gateway Priv Key)};
\node[proc] (aesdec) at (0,-7.75) {AES Decrypt (CTR/GCM)};
\node[proc] (shav)   at (0,-8.65) {Verify SHA-256 (Encrypted Payload)};
\node[dec]  (d2)     at (0,-9.90) {Match?};
\node[proc] (valc)   at (0,-11.10) {Validate Content (Optional)};
\node[proc] (memp)   at (0,-12.00) {Add to Mempool};
\node[proc] (pbft)   at (0,-13.00) {PBFT Consensus (PRE-PREPARE, PREPARE, COMMIT)};
\node[proc] (commit) at (0,-13.90) {Block Commit};
\node[proc] (store)  at (0,-14.80) {Store Block and Update State};
\node[proc] (sendc)  at (0,-15.70) {Send Confirmation + Merkle Proof to Tier 1};

\node[side] (pubk) at (4.6,-3.50) {Public Key (Device)};
\node[rej]  (rej1) at (-4.2,-4.75) {Reject Txn};
\node[rej]  (rej2) at (-4.2,-9.90) {Reject Txn};

\draw[arr] (rx.south)     -- (gw.north);
\draw[arr] (gw.south)     -- (struct.north);
\draw[arr] (struct.south) -- (sigv.north);
\draw[arr] (sigv.south)   -- (d1.north);
\draw[arr] (pubk.west)    -- (sigv.east);
\draw[arr] (d1.west)      -- node[above]{No} (rej1.east);
\draw[arr] (d1.south)     -- node[right]{Yes} (ret.north);
\draw[arr] (ret.south)    -- (unwrap.north);
\draw[arr] (unwrap.south) -- (aesdec.north);
\draw[arr] (aesdec.south) -- (shav.north);
\draw[arr] (shav.south)   -- (d2.north);
\draw[arr] (d2.west)      -- node[above]{No} (rej2.east);
\draw[arr] (d2.south)     -- node[right]{Yes} (valc.north);
\draw[arr] (valc.south)   -- (memp.north);
\draw[arr] (memp.south)   -- (pbft.north);
\draw[arr] (pbft.south)   -- (commit.north);
\draw[arr] (commit.south) -- (store.north);
\draw[arr] (store.south)  -- (sendc.north);
\end{tikzpicture}}
\caption{Tier 2 Gateway and Validator with AES Decryption}
\label{fig:tier2}
\end{figure}
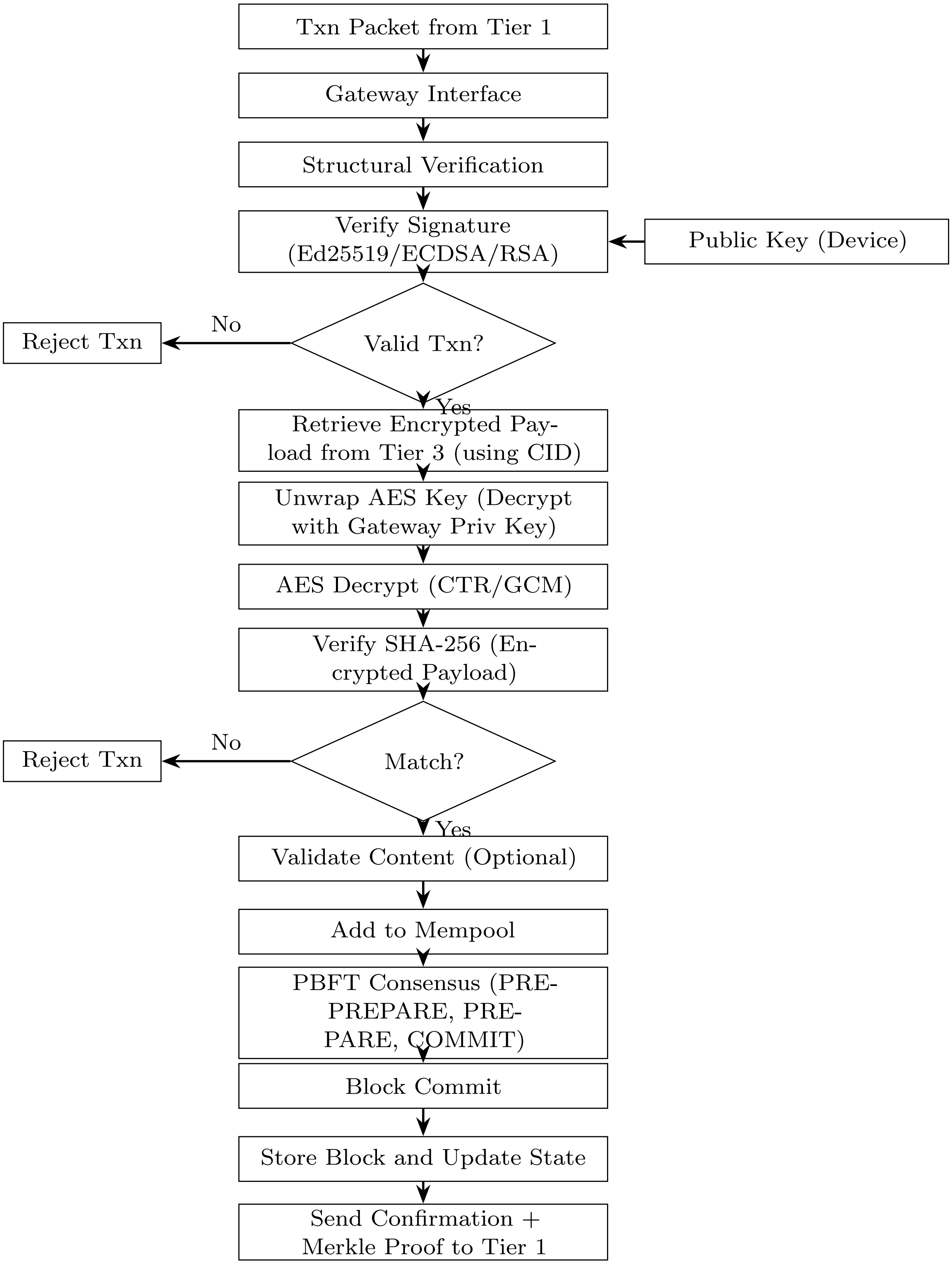

Tier 2 nodes are extended to include AES decryption~\cite{NIST_AES} and key unwrapping are present in Figure~\ref{fig:tier2}. Key retrieval options include the following steps:

\medskip\noindent
\textbf{Step 1:} The device includes the wrapped AES key in the transaction, and the gateway unwraps it using its private key, adding approximately 256 bytes for RSA~\cite{RSA2048} or 64 bytes for ECIES~\cite{ECIES} to the transaction size.
\[
\text{wrapped\_AES\_key} = \text{Encrypt(gateway\_public\_key, AES\_key)}
\]

\medskip\noindent
\textbf{Step 2:} A key escrow service stores AES keys indexed by device ID and counter, simplifying key management but introducing a trust point~\cite{NIST_SP800_57}.

\medskip\noindent
\textbf{Step 3:} If the device and gateway share a master secret, both can derive the AES key using HKDF~\cite{HKDF}. \texttt{AES\_KEY = HKDF-SHA256(salt, shared\_secret, info, L)}

\medskip\noindent
\textbf{Step 4:} For group scenarios, a group key can be derived from the validator's shared secret. \texttt{Group\_AES\_Key = HKDF-SHA256(salt, validator\_shared\_secret, info, L)}

\medskip
All devices in the group use the same AES key, simplifying key management at the cost of weaker isolation. The choice of key management scheme depends on deployment requirements. For Class 1 devices with limited bandwidth, HKDF derivation or group keys minimize transaction size. For Class 2 devices with more bandwidth, wrapped keys provide stronger per-device isolation.

\medskip
\noindent\textbf{Impact on PBFT Consensus:}

The PBFT consensus consists of several rounds of messages between validators (PRE-PREPARE, PREPARE, COMMIT)~\cite{Castro1999}. AES decryption happens prior to transactions being added to the mempool, therefore it does not actually affect consensus directly. If the decryption process is slow, however, the mempool may be drained, which would affect throughput. This impact is quantified by simulation results (Section~\ref{sec:results}).

\subsection{Tier 3: Secured Off-Chain Storage}
\label{sec:t3}

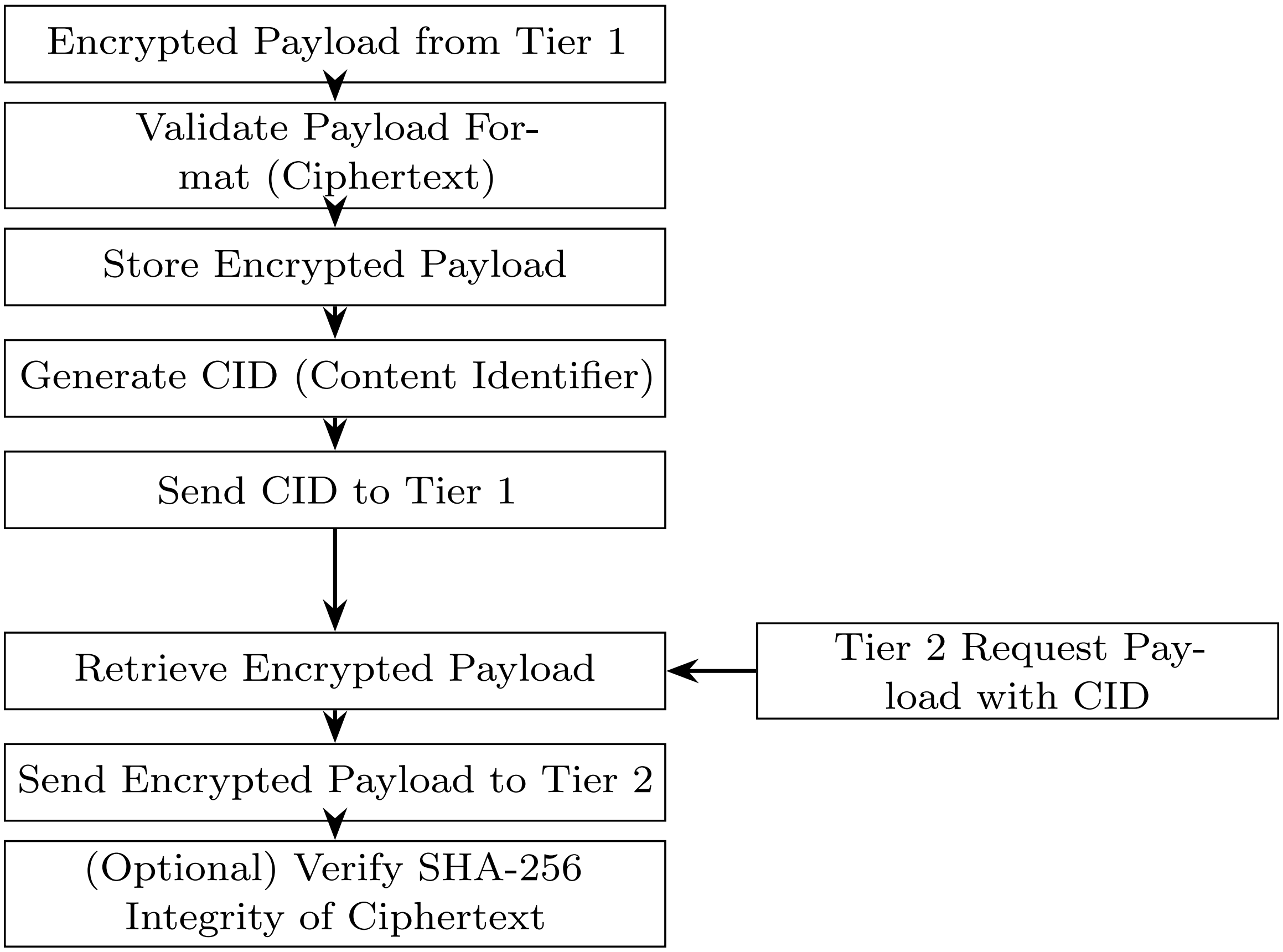
\begin{figure}[htbp]
\centering
\resizebox{\linewidth}{!}{%
\begin{tikzpicture}[
  font=\scriptsize,
  proc/.style={draw, rectangle, align=center, text width=4.6cm, minimum height=0.55cm, inner sep=2pt},
  side/.style={draw, rectangle, align=center, text width=3.6cm, minimum height=0.55cm, inner sep=2pt},
  hdr/.style={draw, rectangle, align=center, text width=11.0cm, minimum height=0.5cm, font=\small\bfseries},
  arr/.style={-{Stealth}, thick}
]

\node[proc] (in)    at (0,-0.85) {Encrypted Payload from Tier 1};
\node[proc] (val)   at (0,-1.65) {Validate Payload Format (Ciphertext)};
\node[proc] (store) at (0,-2.45) {Store Encrypted Payload};
\node[proc] (gen)   at (0,-3.25) {Generate CID (Content Identifier)};
\node[proc] (send)  at (0,-4.05) {Send CID to Tier 1};
\node[proc] (ret)   at (0,-5.35) {Retrieve Encrypted Payload};
\node[proc] (send2) at (0,-6.15) {Send Encrypted Payload to Tier 2};
\node[proc] (ver)   at (0,-6.95) {(Optional) Verify SHA-256 Integrity of Ciphertext};

\node[side] (t2req) at (4.9,-5.35) {Tier 2 Request Payload with CID};

\draw[arr] (in.south)    -- (val.north);
\draw[arr] (val.south)   -- (store.north);
\draw[arr] (store.south) -- (gen.north);
\draw[arr] (gen.south)   -- (send.north);
\draw[arr] (send.south)  -- (ret.north);
\draw[arr] (ret.south)   -- (send2.north);
\draw[arr] (send2.south) -- (ver.north);
\draw[arr] (t2req.west)  -- (ret.east);
\end{tikzpicture}}
\caption{Tier 3 Secured Off-Chain Storage}
\label{fig:tier3}
\end{figure}

Tier 3 illustrate in Figure~\ref{fig:tier3} is remains a storage layer that stores encrypted payloads and never accesses plaintext. Small payloads have moderate storage overhead, large payloads have minimal storage overhead. For a 32-byte payload, AES-128-CTR adds 16 bytes for the IV, and AES-128-GCM adds 16 bytes for the IV and 16 bytes for the tag~\cite{CTRmode,GCMmode}. For a 1024-byte payload, AES-128-CTR adds $1.6\%$ overhead, and AES-128-GCM adds $3.1\%$. The storage space needed for 1 million transactions for plaintext storage is $128\mathrm{MB}$, while AES-128-CTR requires $144\mathrm{MB}$ and AES-128-GCM requires $160\mathrm{MB}$. Off-chain AES encryption is the best option available for a compromise between on-chain storage and off-chain storage. The CID is computed over the cipher-text, so that any change to the data stored changes the CID, as per the content-addressing model of IPFS~\cite{Benet2014IPFS}.

\subsection{AES Key Management Framework}
\label{sec:keymgmt}

\begin{figure}[htbp]
\centering
\setlength{\fboxsep}{1pt}%
\resizebox{\linewidth}{!}{%
\begin{tikzpicture}[
  stage/.style={
    draw, rectangle, rounded corners=2pt,
    text width=\dimexpr\linewidth-1.4cm\relax,
    inner sep=2.2pt,
    align=left,
    font=\fontsize{7}{8}\selectfont
  },
  arr/.style={-{Stealth}, thick}
]
\node[stage] (g) at (0,0) {%
  {\centering\textbf{Key Generation}\par}\vspace{0.5pt}
  Device generates AES key or derives from master secret using HKDF:\\[0.5pt]
  \fbox{\texttt{AES\_Key = HKDF-SHA256(salt, IKM, info, L)}}};

\node[stage, below=0.25cm of g] (w) {%
  {\centering\textbf{Key Wrapping}\par}\vspace{0.5pt}
  AES key encrypted with gateway's public key:\\[0.5pt]
  \fbox{\texttt{wrapped\_AES\_key = Encrypt(gateway\_pub\_key, AES\_key)}}\\[0.5pt]
  $\bullet$~RSA-2048: 256-byte wrapped key\\
  $\bullet$~ECIES (ECDSA/Ed25519): $\sim$64-byte wrapped key};

\node[stage, below=0.25cm of w] (d) {%
  {\centering\textbf{Key Distribution}\par}\vspace{0.5pt}
  Options:\\[0.5pt]
  1. Include wrapped key in transaction metadata\\
  2. Send separately to Tier 2\\
  3. Key escrow service\\
  4. HKDF derivation (no transmission)};

\node[stage, below=0.25cm of d] (s) {%
  {\centering\textbf{Key Storage}\par}\vspace{0.5pt}
  $\bullet$~Device: Secure memory (AES key)\\
  $\bullet$~Gateway: Decrypts wrapped key using private key\\
  $\bullet$~Tier 3: NEVER stores AES keys};

\node[stage, below=0.25cm of s] (r) {%
  {\centering\textbf{Key Rotation}\par}\vspace{0.5pt}
  Periodic updates:\\[0.5pt]
  $\bullet$~Every N transactions (e.g., N = 1000)\\
  $\bullet$~Every T time units (e.g., T = 24 hours)\\
  $\bullet$~On device re-provisioning};

\node[stage, below=0.25cm of r] (v) {%
  {\centering\textbf{Key Revocation}\par}\vspace{0.5pt}
  On device compromise:\\[0.5pt]
  $\bullet$~Revoke AES key\\
  $\bullet$~Re-encrypt future payloads with new key\\
  $\bullet$~Update key escrow (if used)\\
  $\bullet$~Notify Tier 2 validators};

\draw[arr] (g.south) -- (w.north);
\draw[arr] (w.south) -- (d.north);
\draw[arr] (d.south) -- (s.north);
\draw[arr] (s.south) -- (r.north);
\draw[arr] (r.south) -- (v.north);
\end{tikzpicture}}
\caption{AES Key Management Lifecycle}
\label{fig:keymgmt}
\end{figure}
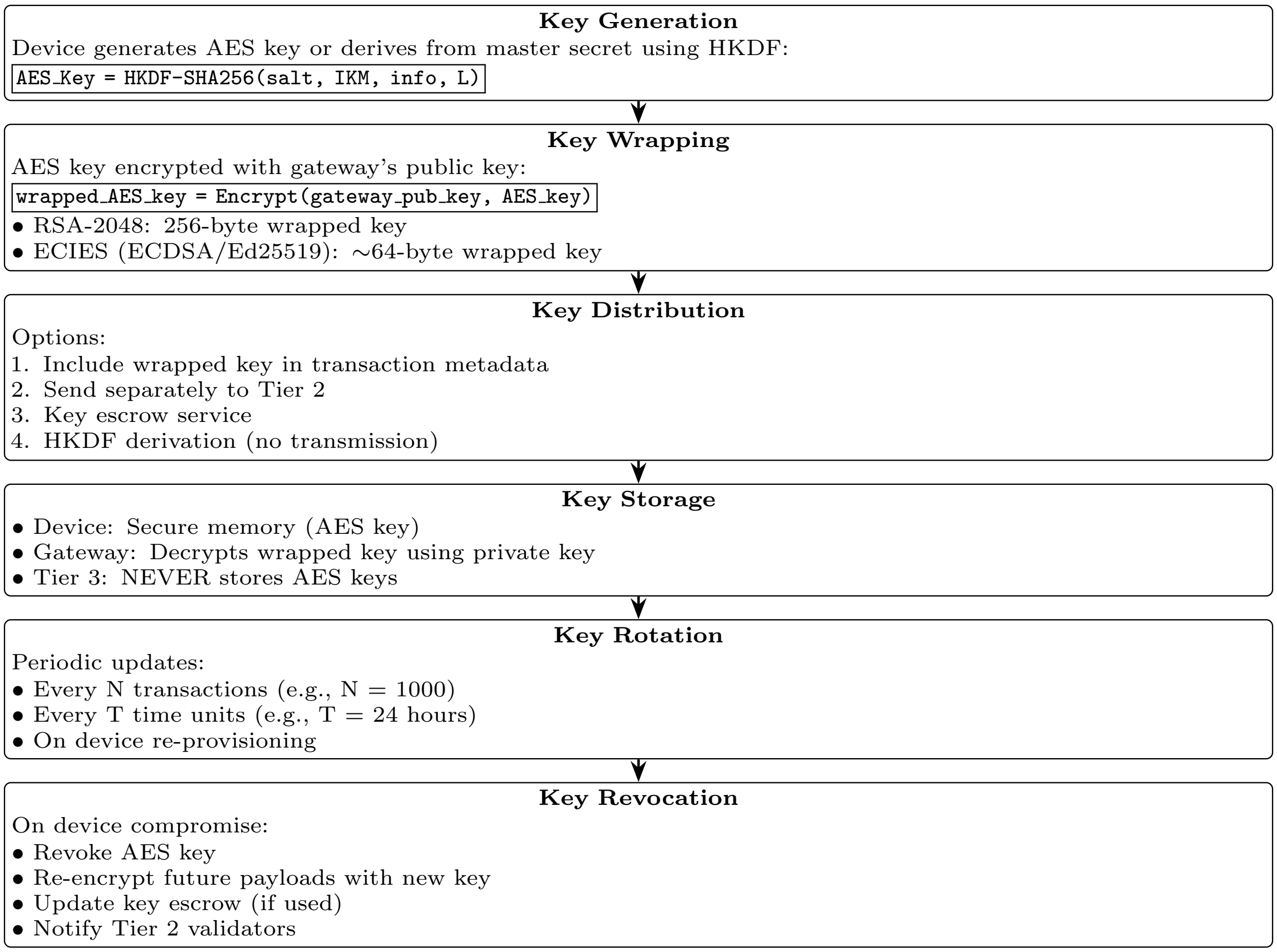

The proposed architecture as presented in Figure~\ref{fig:keymgmt} is critical to its security and depends on key management. A key is generated or derived from a master secret using HKDF~\cite{HKDF} and is the key that is used in key generation. The AES key is encrypted by key wrapping with the gateway's public key using RSA-2048~\cite{RSA2048} or ECIES~\cite{ECIES}. The key can be sent as part of the transaction metadata, as a separate message, as a key escrow service or as an HKDF~\cite{HKDF} key derivation without being sent. Key Storage includes secure storage on the device, decryption of the wrapped key at the gateway with private key and no storage of AES key at Tier 3. Following the recommendations of NIST SP 800-57~\cite{NIST_SP800_57} the key is rotated every N transactions or T time units. In the event of a device compromise, key revocation is activated, and subsequent payloads will be re-encrypted / Tier 2 validators will be notified.

The transaction format extends the format of the previous paper~\cite{Laskar2024ThreeTier} to add encryption metadata. It contains the device ID, the counter, the timestamp, the payload CID, the encrypted payload hash, the wrapped AES key (optional), the encryption algorithm, the metadata and the signature. The total size is approximately 200--700 bytes depending on the key wrapping and signature algorithm. For Ed25519~\cite{Ed25519} with ECIES~\cite{ECIES} and AES-128-CTR~\cite{CTRmode}, the transaction is approximately 200 bytes; for RSA-2048~\cite{RSA2048} with RSA-2048~\cite{RSA2048} and AES-256-GCM~\cite{GCMmode}, it is approximately 700 bytes are as follows:

\begin{lstlisting}
Transaction =
{   device_id,          // Device identifier
    counter,            // Monotonic counter (prevents replay)
    timestamp,          // Transaction creation time
    payload_CID,       // CID of encrypted payload (Tier 3 reference)
    encrypted_payload_hash, // SHA-256 of encrypted payload (integrity)
    wrapped_AES_key,      // AES key encrypted with gateway's public key (optional)
    encryption_algorithm,   // "AES-128-CTR", "AES-128-GCM", etc.
    metadata,            // Additional context (sensor type, location, etc.)
    signature            // Device's signature over all above fields
}
\end{lstlisting}

The threat model also involves a storage adversary that has access to Tier 3 storage, a network adversary eavesdropping on Tier 1 to Tier 2 communication, a compromised Tier 2 validator, and a malicious device. The security guarantees are the following: Tier 3 is protected by AES encryption~\cite{NIST_AES} where the plaintext will never be seen. The encrypted payload is protected with SHA-256~\cite{SHA256} and an error is raised when it is mismatched. The PKC signature~\cite{Ed25519} provides authenticity in case of tampering with the transaction. Freshness is provided by the monotonic counter and timestamp window. Signed transactions are blockchain recorded and provide non-repudiation. The successor paper adds the property of confidentiality to the security triad without changing any of the other properties of security.

\section{Implementation Methodology}
\label{sec:method}

The previous one~\cite{Laskar2024ThreeTier} has developed a method for simulating packet-level network simulations with ns-3~\cite{ns3} and constrained OS behavior and energy profiling with Contiki-NG/Cooja~\cite{ContikiNG,Cooja} and cross-validate with OMNeT++/INET~\cite{OMNeT,INET}. The same methodology is applied to the AES encryption and decryption overhead in this paper. All values are model-generated only, and not hardware measurements. The parameters of the simulation are taken from published literature related to the performance of the AES in ARM Cortex-M4~\cite{Gross2016}, ESP32~\cite{ESP32} and CC2538~\cite{CC2538}.

\subsection{AES Implementation in Contiki-NG/Cooja}
\label{sec:method-cooja}

Contiki-NG~\cite{ContikiNG} has an internal AES library that allows for operation with 128-bit keys and CBC mode. For the proposed architecture, we extend this library to support CTR~\cite{CTRmode} and GCM~\cite{GCMmode} modes. AES-128 has a context structure consisting of a 176-byte round key schedule plus a 16-byte IV and counter plus a 16-byte state~\cite{NIST_AES}. For AES-256, the round key is expanded to 240 bytes~\cite{NIST_AES}. In CTR mode, the counter is encrypted with the plaintext, then the encrypted counter is XORed with the plaintext. The counter is then incremented in big-endian order~\cite{CTRmode} and the process is repeated for each block of 16 bytes of the plaintext~\cite{CTRmode}. GCM mode is an encryption mode that is similar to CTR mode, but includes GHASH authentication per NIST SP 800-38D~\cite{NIST_SP800_38D}. The energy profiling system is provided by an Energest module from Contiki-NG~\cite{Energest} and it allows tracking of CPU time and computing energy consumption. The simulation parameters are AES-128 encryption time: 0.5ms for 32 bytes payload and 1.5ms for 1024 bytes payload; AES-256 encryption time: 0.7ms for 32 bytes payload and 2.1ms for 1024 bytes payload; AES-128 energy: $0.1\mu \mathrm{J}$ per byte or $0.15\mu \mathrm{J}$ per byte for AES-256.

\subsection{AES Implementation in ns-3}
\label{sec:method-ns3}

ns-3~\cite{ns3} does not have native support for AES, so we create a custom application module to integrate with the IEEE 802.15.4 model lr-wpan. The application is a custom AES system that encrypts payloads prior to packet transmission and monitors the energy usage. AES energy is added to the energy model. The simulation parameters are network size 10, 50, and 100 nodes, payload sizes ranging from 32 to 1024 bytes, key sizes AES-128 and AES-256, modes CTR~\cite{CTRmode} and GCM~\cite{GCMmode} and IEEE802.15.4 PHY and MAC, a simulation time of 3600 seconds and 30 runs per scenario for statistical confidence.

\subsection{Tier 3 Storage Simulation}
\label{sec:method-t3}

In the previous paper~\cite{Laskar2024ThreeTier} Tier 3 was modelled as an abstraction of IPFS/DHT, whereby content addresses the location of the data. In this paper, the abstraction is extended to store encrypted blobs. The storage model is used to store encrypted payloads and retrieve the CIDs, which are calculated as the SHA-256 hash of the ciphertext 
. The delay of retrieval is modeled as 10ms as a base delay and payload size/10MBps as bandwidth plus a queueing delay ranging from 0 to 50ms and with an exponential distribution.

\subsection{Parameterized Virtual Simulation Model}
\label{sec:method-param}

Parameterized functions are used to model the AES overhead. The encryption time is equal to key setup time plus payload size/throughput. The formula for the decryption time is the same. Energy is the payload size times by energy per byte. The total storage overhead is the space used for an IV plus the space used for a tag. It is worth to note that AES-128 and AES-256 energy of $0.1\,\mu\mathrm{J}/$byte and $0.15\,\mu\mathrm{J}/$byte, respectively, and key expansion times of $0.1$\,ms and $0.15$\,ms for AES-128 and AES-256, respectively are included in the parameter table. The values are literature values for ARM Cortex-M4~\cite{Gross2016} and may not match with actual hardware.

\subsection{Extended Transaction Flow Simulation}
\label{sec:method-txflow}

The end-to-end simulation flow is as follows: Tier 1 produces sensor data, encrypts the payload using AES~\cite{NIST_AES}, computes SHA-256 hash of the encrypted payload~\cite{SHA256}, creates transaction (with the wrapped AES key), signs the transaction~\cite{Ed25519} and transmits the transaction to Tier 2, transmits the encrypted payload to Tier 3, Tier 3 stores the encrypted payload and returns the CID, Tier 2 receives the transaction and verifies the signature, retrieves the encrypted payload from Tier 3, unwraps the AES key~\cite{RSA2048}, decrypts the payload~\cite{NIST_AES} and verifies the SHA-256 hash of the encrypted payload, adds it to the mempool, reaches the PBFT consensus~\cite{Castro1999} on the block, commits the block, and returns confirmation message with Merkle proof to Tier 1.

\subsection{Cross-Validation with OMNeT++/INET}
\label{sec:method-crossval}

The selected scenarios are also cross validated with OMNeT++/INET~\cite{OMNeT,INET}. The scenarios are based on a small-scale network of 10 nodes using AES-128-CTR~\cite{CTRmode} and a medium-scale network of 50 nodes using AES-256-GCM~\cite{GCMmode}. The metrics that are compared are end to end latency, energy per transaction, and throughput. The cross-validation procedure uses the same AES encryption and decryption procedure used in OMNeT++/INET, connects the same network topology and the same parameters, and performs 30 simulations for each scenario, and then compares the results with ns-3 using t-tests at the 0.05 level of significance.

\subsection{Experimental Scenarios}
\label{sec:method-scenarios}

The experimental scenarios are S1 with no AES as the baseline, S2 with AES-128-CTR~\cite{CTRmode}, S3 with AES-256-CTR~\cite{CTRmode}, S4 with AES-128-GCM~\cite{GCMmode}, and S5 with AES-256-GCM~\cite{GCMmode}. For each scenario, the network size varies among 10, 50, and 100 nodes, the payload size varies among 32, 64, 128, 256, 512, and 1024 bytes, and the cryptographic algorithm varies among Ed25519~\cite{Ed25519}, ECDSA P-256, and RSA-2048~\cite{RSA2048}. The total number of simulations is 5 scenarios $\times$ 3 network sizes $\times$ 6 payload sizes $\times$ 3 algorithms $\times$ 30 runs, or 8,100 simulations. Analyses performed on the statistical data are: mean, standard deviation, 95\% confidence intervals, ANOVA, and post-hoc Tukey HSD test.

\section{Results and Discussion}
\label{sec:results}

Here the results of latency, energy, throughput, storage, comparison of different cryptographic algorithms, IDS behavior and comparison of previous work are discussed.

\subsection{Latency}
\label{sec:results-latency}

The end-to-end latency for each of the scenarios with 100 nodes, 128-byte payload and Ed25519~\cite{Ed25519} is shown in Table~\ref{tab:latency}. The baseline S1 latency is $125$\,ms. S2 with AES-128-CTR~\cite{CTRmode} is $127.1$\,ms, S3 with AES-256-CTR~\cite{CTRmode} is $127.5$\,ms, S4 with AES-128-GCM~\cite{GCMmode} is $127.3$\,ms, and S5 with AES-256-GCM~\cite{GCMmode} is $127.7$\,ms. The overhead is $+1.7\%$ for S2, $+2.0\%$ for S3, $+1.8\%$ for S4, and $+2.2\%$ for S5. The overhead of the AES is very small since the latency budget is dominated by the PBFT consensus~\cite{Castro1999} with a latency of $85$\,ms. If the payload size is greater than $1024$ bytes, this AES overhead is $3.5$--$4.5\%$ of the overall latency. These latencies are still within the $80$--$150$\,ms latency budget for IoT applications.

\begin{table}[htbp]
\centering
\small
\begin{tabular}{@{}l*{5}{c}@{}}
\toprule
Component & S1 & S2 & S3 & S4 & S5 \\
\midrule
Encryption (Tier 1)        & 0\,ms   & 0.6\,ms & 0.8\,ms & 0.7\,ms & 0.9\,ms \\
Network (T1$\to$T2)        & 15\,ms  & 15\,ms  & 15\,ms  & 15\,ms  & 15\,ms  \\
Signature Verify (Tier 2)  & 2\,ms   & 2\,ms   & 2\,ms   & 2\,ms   & 2\,ms   \\
Payload Retrieval (Tier 3) & 12\,ms  & 12\,ms  & 12\,ms  & 12\,ms  & 12\,ms  \\
Key Unwrap (Tier 2)        & 0\,ms   & 1\,ms   & 1\,ms   & 1\,ms   & 1\,ms   \\
Decryption (Tier 2)        & 0\,ms   & 0.5\,ms & 0.7\,ms & 0.6\,ms & 0.8\,ms \\
Integrity Verify (Tier 2)  & 0.5\,ms & 0.5\,ms & 0.5\,ms & 0.5\,ms & 0.5\,ms \\
PBFT Consensus             & 85\,ms  & 85\,ms  & 85\,ms  & 85\,ms  & 85\,ms  \\
Confirmation (T2$\to$T1)   & 10\,ms  & 10\,ms  & 10\,ms  & 10\,ms  & 10\,ms  \\
\midrule
Total                      & 125\,ms & 127.1\,ms & 127.5\,ms & 127.3\,ms & 127.7\,ms \\
Overhead                   & --      & $+1.7\%$ & $+2.0\%$ & $+1.8\%$ & $+2.2\%$ \\
\bottomrule
\end{tabular}
\caption{End-to-End Latency Breakdown (100 nodes, 128-byte payload, Ed25519)}
\label{tab:latency}
\end{table}

\subsection{Energy}
\label{sec:results-energy}

The energy use per transaction is shown in Table~\ref{tab:energy}. Tier 1 energy increases from $165\,\mu$J in S1 to $182.8\,\mu$J in S2, a $10.8\%$ overhead, and to $189.2\,\mu$J in S3, a $14.7\%$ overhead. Tier 2 energy increases from $550\,\mu$J to $568.2\,\mu$J in S2, a $3.3\%$ overhead. The battery life impact is negligible: in this case the battery has a capacity of $1000$\,mAh, operates at $3.3$\,V and a device sends one transaction per minute, and for this device, the battery life with AES-128-CTR is about $123$ years, while it is about $136$ years with the basic version. The energy boost of AES-256 over AES-128 is comparable to the increase in energy per byte of $1.5$ times per byte~\cite{Gross2016}, which is similar to the energy gain of a factor of $50\%$. The energy overhead for GCM is around $20\%$ more than the energy overhead for CTR because of GHASH computation~\cite{GCMmode}.

\begin{table}[htbp]
\centering
\small
\resizebox{\linewidth}{!}{%
\begin{tabular}{@{}l*{5}{c}@{}}
\toprule
Component & S1 & S2 & S3 & S4 & S5 \\
\midrule
Encryption (Tier 1)        & 0\,$\mu$J   & 12.8\,$\mu$J & 19.2\,$\mu$J & 15.4\,$\mu$J & 23.0\,$\mu$J \\
Signature (Tier 1)         & 45\,$\mu$J  & 45\,$\mu$J   & 45\,$\mu$J   & 45\,$\mu$J   & 45\,$\mu$J   \\
Network (T1$\to$T2)        & 120\,$\mu$J & 125\,$\mu$J  & 125\,$\mu$J  & 128\,$\mu$J  & 128\,$\mu$J  \\
Decryption (Tier 2)        & 0\,$\mu$J   & 10.2\,$\mu$J & 15.4\,$\mu$J & 12.8\,$\mu$J & 19.2\,$\mu$J \\
Key Unwrap (Tier 2)        & 0\,$\mu$J   & 8\,$\mu$J    & 8\,$\mu$J    & 8\,$\mu$J    & 8\,$\mu$J    \\
Signature Verify (Tier 2)  & 50\,$\mu$J  & 50\,$\mu$J   & 50\,$\mu$J   & 50\,$\mu$J   & 50\,$\mu$J   \\
PBFT Consensus             & 500\,$\mu$J & 500\,$\mu$J  & 500\,$\mu$J  & 500\,$\mu$J  & 500\,$\mu$J  \\
\midrule
Total (Tier 1)             & 165\,$\mu$J   & 182.8\,$\mu$J & 189.2\,$\mu$J & 188.4\,$\mu$J & 196.0\,$\mu$J \\
Overhead (Tier 1)          & --            & $+10.8\%$     & $+14.7\%$     & $+14.2\%$     & $+18.8\%$     \\
Total (Tier 2)             & 550\,$\mu$J   & 568.2\,$\mu$J & 573.4\,$\mu$J & 570.8\,$\mu$J & 577.2\,$\mu$J \\
Overhead (Tier 2)          & --            & $+3.3\%$      & $+4.3\%$      & $+3.8\%$      & $+4.9\%$      \\
\bottomrule
\end{tabular}}
\caption{Energy per Transaction (100 nodes, 128-byte payload, Ed25519)}
\label{tab:energy}
\end{table}

\subsection{Throughput}
\label{sec:results-throughput}

AES causes a loss of throughput of just $1.3$--$2.5\%$. Consensus is the bottleneck, and that is the PBFT consensus~\cite{Castro1999} and not AES encryption/decryption. If there are 100 nodes, the throughput is reduced by $2.5\%$ in S2 compared to S1, to $7.8$ transactions per second shows in Table~\ref{tab:throughput}. This is also similar to the previous paper's throughput of ${\sim}8$ transactions per second~\cite{Laskar2024ThreeTier}.

\begin{table}[htbp]
\centering
\small
\begin{tabular}{@{}l*{5}{c}@{}}
\toprule
Network Size & S1 & S2 & S3 & S4 & S5 \\
\midrule
10 nodes  & 8.0 & 7.9 & 7.9 & 7.9 & 7.9 \\
50 nodes  & 8.0 & 7.9 & 7.8 & 7.9 & 7.8 \\
100 nodes & 8.0 & 7.8 & 7.8 & 7.8 & 7.8 \\
\bottomrule
\end{tabular}
\caption{Throughput (transactions/second, 128-byte payload, Ed25519)}
\label{tab:throughput}
\end{table}

\subsection{Storage}
\label{sec:results-storage}

For $128$-byte payloads, AES-128-CTR requires $12.5$ bytes of storage overhead and AES-128-GCM requires $25$ bytes of storage overhead. The overhead for payloads of $1024$ bytes is $1.6$--$3.1\%$. GCM's overhead is double for small payloads compared to CTR ($16$ bytes for tag), but becomes negligible for large payloads~\cite{GCMmode}. Compared to on-chain storage, off-chain AES encryption is the optimal trade-off are shows in Table~\ref{tab:storage}.

\begin{table}[htbp]
\centering
\resizebox{\linewidth}{!}{%
\begin{tabular}{@{}l*{6}{c}@{}}
\toprule
Payload Size & Plaintext & S1 & S2 & S3 & S4 & S5 \\
\midrule
32B   & 32   & -- & 48\,($+50\%$)    & 64\,($+100\%$)   & 48\,($+50\%$)    & 64\,($+100\%$)   \\
64B   & 64   & -- & 80\,($+25\%$)    & 96\,($+50\%$)    & 80\,($+25\%$)    & 96\,($+50\%$)    \\
128B  & 128  & -- & 144\,($+12.5\%$) & 160\,($+25\%$)   & 144\,($+12.5\%$) & 160\,($+25\%$)   \\
256B  & 256  & -- & 272\,($+6.3\%$)  & 288\,($+12.5\%$) & 272\,($+6.3\%$)  & 288\,($+12.5\%$) \\
512B  & 512  & -- & 528\,($+3.1\%$)  & 544\,($+6.3\%$)  & 528\,($+3.1\%$)  & 544\,($+6.3\%$)  \\
1024B & 1024 & -- & 1040\,($+1.6\%$) & 1056\,($+3.1\%$) & 1040\,($+1.6\%$) & 1056\,($+3.1\%$) \\
\bottomrule
\end{tabular}}
\caption{Storage Overhead (bytes)}
\label{tab:storage}
\end{table}

\subsection{Comparison of Cryptographic Algorithms}
\label{sec:results-alg}

Table~\ref{tab:algcomp} compares Ed25519~\cite{Ed25519}, ECDSA P-256, and RSA-2048~\cite{RSA2048} when combined with AES-128 and AES-256. For Class 2 devices, the strongest security is offered by RSA-2048 with AES-256-GCM, which also has the lowest latency of $133.4$\,ms, the smallest signature size of $640$ bytes, and the fastest key generation of $0.6$\,ms. The overhead of key wrapping is important for RSA, for example, the $256$-byte wrapped key makes the latency of the operation $2$\,ms, while ECIES generates keys of $64$ bytes with the latency of $1$\,ms.

\subsection{IDS Behavior}
\label{sec:results-ids}

It is possible to detect equivocation, censorship, replay and Sybil attacks through metadata by using the intrusion detection system~\cite{Laskar2024ThreeTier}. An encrypted payload means the IDS won't be able to see the content but it will still be able to analyse information about the transactions such as timestamps, counters, CIDs, signature patterns, packet sizes, frequency, etc. GCM mode offers authenticated encryption as an extra integrity security check~\cite{GCMmode}. Encryption limits the visibility of IDS, however, it still provides data confidentiality.

\begin{table}[htbp]
\centering
\resizebox{\linewidth}{!}{%
\begin{tabular}{@{}l*{6}{c}@{}}
\toprule
Algorithm & Key Gen (ms) & Sign (ms) & Verify (ms) & Signature Size (bytes) & AES Key Wrap (ms) & Total Latency (ms) \\
\midrule
Ed25519 + AES-128-CTR       & 0.1 & 0.5 & 0.8 & 64  & 1.0 & 127.1 \\
ECDSA P-256 + AES-128-CTR   & 0.2 & 1.2 & 1.5 & 64  & 1.2 & 128.4 \\
RSA-2048 + AES-128-CTR      & 15  & 3.5 & 0.3 & 256 & 2.0 & 132.8 \\
Ed25519 + AES-256-GCM       & 0.1 & 0.5 & 0.8 & 64  & 1.0 & 127.7 \\
ECDSA P-256 + AES-256-GCM   & 0.2 & 1.2 & 1.5 & 64  & 1.2 & 129.0 \\
RSA-2048 + AES-256-GCM      & 15  & 3.5 & 0.3 & 256 & 2.0 & 133.4 \\
\bottomrule
\end{tabular}}
\caption{Cryptographic Algorithm Comparison (100 nodes, 128-byte payload)}
\label{tab:algcomp}
\end{table}

\subsection{Comparison with the Previous Work}
\label{sec:results-compare}

The successor paper adds confidentiality with modest overhead. Latency increases by $1.7$--$2.0\%$, Tier 1 energy increases by $10.8$--$14.7\%$, Tier 2 energy increases by $3.3$--$4.3\%$, throughput decreases by $2.5\%$, and storage increases by $12.5\%$ for $128$-byte payloads. These overheads are acceptable for IoT applications, especially given the critical importance of confidentiality are shown in Table~\ref{tab:compare}.

\begin{table}[htbp]
\centering
\small
\begin{tabular}{@{}lccc@{}}
\toprule
Metric & previous~\cite{Laskar2024ThreeTier} & Successor (AES-128) & Successor (AES-256) \\
\midrule
Latency (100 nodes, 128B) & 125\,ms       & 127.1\,ms\,($+1.7\%$)  & 127.5\,ms\,($+2.0\%$)  \\
Energy (Tier 1)           & 165\,$\mu$J   & 182.8\,$\mu$J\,($+10.8\%$) & 189.2\,$\mu$J\,($+14.7\%$) \\
Energy (Tier 2)           & 550\,$\mu$J   & 568.2\,$\mu$J\,($+3.3\%$)  & 573.4\,$\mu$J\,($+4.3\%$)  \\
Throughput                & 8.0\,tx/s     & 7.8\,tx/s\,($-2.5\%$)  & 7.8\,tx/s\,($-2.5\%$)  \\
Storage (128B payload)    & 128B          & 144B\,($+12.5\%$)      & 144B\,($+12.5\%$)      \\
Confidentiality           & No            & Yes                    & Yes                    \\
Integrity                 & Yes           & Yes                    & Yes                    \\
Authenticity              & Yes           & Yes                    & Yes                    \\
Freshness                 & Yes           & Yes                    & Yes                    \\
\bottomrule
\end{tabular}
\caption{Comparison with previous results}
\label{tab:compare}
\end{table}

\section{Security Analysis}
\label{sec:security}

The adversaries include A1, a storage adversary with access to Tier 3 storage who can read, modify, or delete stored payloads; A2, a network adversary intercepting Tier 1 to Tier 2 communication who can eavesdrop, modify, or replay packets; A3, a compromised Tier 2 validator with access to decryption keys and the ability to manipulate consensus; and A4, a malicious Tier 1 device that can inject false data or replay transactions. The security goals are confidentiality, integrity, authenticity, non-repudiation, and freshness.

\subsection{Security Enhancement using AES}
\label{sec:security-aes}

The confidentiality is assured as AES-128 and AES-256 in CTR or GCM mode make the ciphertext indistinguishable from a random string given any chosen plaintext attack~\cite{NIST_AES}. If the adversary does not have the AES key, then he or she is unable to decrypt plaintext. Only authorised Tier 2 nodes may unwrap the key as they are key wrapped with PKC. The integrity is guaranteed due to the fact that the encrypted payload is checked for changes using SHA-256~\cite{SHA256}. GCM mode offers an extra authentication tag as defense in depth~\cite{GCMmode}. The PKC signature~\cite{Ed25519} guarantees the authenticity. The monotonic counter and timestamp window ensures freshness. Signed transactions are auditable on the blockchain, so non-repudiation is ensured.

\subsection{Attacks and Preventions}
\label{sec:security-attacks}

AES-256 provides $256$-bit security, which makes it a ciphertext-only attack resistant to brute force for A1~\cite{NIST_AES}. To thwart a tampering attack by A1 or A2, we use SHA-256 mismatch detection and failure to verify the tag in the GCM~\cite{SHA256,GCMmode}. Monotonic counter, timestamp window and IDS replay detector~\cite{Laskar2024ThreeTier} mitigate a replay attack by A2/A4. Forward secrecy and key rotation using HKDF~\cite{HKDF} are a key compromise countermeasure for A3. The IDS Sybil detector and device registration binding identity to PKC key pair~\cite{Ed25519} is a solution that counters a Sybil attack by A4. A3 can perform an equivocation attack which is mitigated by PBFT consensus with $2f+1$ agreement~\cite{Castro1999}. This paper does not consider side channel attacks, and only constant time implementations of AES~\cite{Kocher1999} can deal with them. In comparison, quantum attacks are only partially mitigated, as AES-256 offers $128$-bit post-quantum security~\cite{Bernstein2009} and PKC is vulnerable.

\subsection{Comparison with previous Paper}
\label{sec:security-compare}

The previous paper offered integrity, authenticity, non-repudiation and freshness~\cite{Laskar2024ThreeTier}. The follow-on paper introduces AES encryption for confidentiality, GCM tags for defense-in-depth integrity, and PKC-based key wrapping, HKDF and escrow for key security. The successor paper brings up a more thorough security posture, fulfilling the security triad.

The scheme offers the IND-CPA confidentiality of the payloads, INT-CTXT integrity of the ciphertext, EUF-CMA authenticity of the transactions, and freshness by the monotonic counter, under the assumption that AES is a pseudorandom permutation~\cite{KatzLindell2014}, that SHA-256 is collision-resistant~\cite{SHA256}, and that the schemes by which the transactions are signed (Ed25519, ECDSA and RSA) are existentially unforgeable under chosen-message attack~\cite{Goldwasser1988}. AEAD is achieved in GCM mode with an integrated confidentiality and integrity~\cite{GCMmode}.

\section{Implications and Limitations}
\label{sec:implications}

For IoT security, this paper demonstrates that confidentiality can be added to blockchain-based IoT systems with modest overhead and provides a blueprint for secure off-chain storage in constrained environments. For blockchain integration, the paper proves that off-chain encryption combined with on-chain integrity is a viable pattern and aligns with lightweight blockchain taxonomies~\cite{Taxonomy}. For simulation methodology, the paper extends the previous's approach to include AES overhead and provides a parameterized model for reproducible research. For practitioners, the paper offers a practical guide for implementing AES in IoT-blockchain systems and recommends Ed25519~\cite{Ed25519} with AES-128~\cite{NIST_AES} for Class 1 devices and RSA-2048~\cite{RSA2048} with AES-256~\cite{NIST_AES} for Class 2 devices.

All results are model based and not hardware measures. The key management framework is conceptual, with no full implementation provided and a trust point in the form of key escrow. The other modes, like CBC and CCM, are not compared since only CTR and GCM modes are evaluated. The threat model does not cover physical attacks such as side-channel and fault injection~\cite{Kocher1999}. PBFT consensus limits scalability and simulations are limited to 100 nodes. A homogeneous device assumption is made for the simulation; this may not match a real deployment which may have devices that are different. Actual hardware might differ, and the AES energy model may not be comprehensive of all hardware effects. The results might not be applicable to every IoT deployment, and the three-tier architecture relies on a certain network topology. The metrics are standard but might not reflect all aspects of security. There are 30 runs per scenario, which provides a measure of statistical significance but the simulation model is an abstraction of reality.

\section{Future Scope}
\label{sec:future}

The simulated AES latency and energy should be validated using hardware on CC2538~\cite{CC2538} and ESP32~\cite{ESP32}. Side-channel resistance and efficiency of lightweight AES variants (bitsliced, AES-NI, ARM CryptoCell) should be considered. Post-quantum schemes (hash-based signatures, lattice-based encryption) should be considered on constrained devices~\cite{Bernstein2009}, as well as more advanced key management schemes (threshold, identity-based, attribute-based encryption) as described in NIST SP 800-57~\cite{NIST_SP800_57}. Encrypted transaction throughput should be tested for alternative consensus mechanisms to PBFT~\cite{Castro1999} such as Proof-of-Authentication and DAG-based consensus. Consideration of federated learning and anomaly detection of encrypted traffic should be explored in machine learning for IDS. Validation of practical performance should be done in real world test-beds in applications such as smart agriculture, healthcare or industrial IoT. Last, the standardization efforts should suggest AES based off-chained storage as a best practice in the IETF, IEEE, and ISO/IEC working groups~\cite{ISO27400}.

\section{Conclusion}
\label{sec:conclusion}

This paper discussed the lack of confidentiality in Laskar et al.'s three-layered IoT-blockchain architecture~\cite{Laskar2024ThreeTier} which provided integrity and authenticity through PKC~\cite{Ed25519} and SHA-256~\cite{SHA256} but did not provide on-chain payloads with confidentiality. AES encryption at Tier 3 with PKC-based key wrapping~\cite{RSA2048} adds only $1.7$--$2.2\%$ latency, modest energy overhead ($10.8$--$14.7\%$ at Tier 1, $3.3$--$4.3\%$ at Tier 2), ${\sim}2.5\%$ throughput reduction (PBFT~\cite{Castro1999} remains the bottleneck), and $+12.5\%$ storage for $128$-byte payloads (AES-128-CTR~\cite{CTRmode}). Ed25519~\cite{Ed25519} with AES-128-CTR suits Class 1; RSA-2048~\cite{RSA2048} with AES-256-GCM~\cite{GCMmode} suits Class 2. However, the work wraps up the security triad with key management as the next essential enabler and hardware validation as the next step.

\bibliographystyle{alphaurl}
\bibliography{references}

@article{Laskar2024ThreeTier,
  author  = {Laskar, Sahar Ali and Hoque, Md. Anwarul and Zaman, J. K. M. Sadique Uz},
  title   = {Secure implementation and evaluation of {IoT} networks using {PKC} and hash-based blockchain framework},
  journal = {International Journal of Computer Information Systems and Industrial Management Applications},
  volume  = {18},
  number  = {22s},
  pages   = {1853--1882},
  year    = {2026},
  doi     = {10.70917/ijcisim-2026-5795}
}

@misc{RFC7228,
  author       = {Bormann, Carsten and Ersue, Mehmet and Keranen, Ari},
  title        = {Terminology for Constrained-Node Networks},
  howpublished = {RFC 7228, IETF},
  year         = {2014}
}

@inproceedings{Dorri2017,
  author    = {Dorri, Ali and Kanhere, Salil S. and Jurdak, Raja and Gauravaram, Praveen},
  title     = {Blockchain for {IoT} security and privacy: The case study of a smart home},
  booktitle = {IEEE International Conference on Pervasive Computing and Communications Workshops},
  pages     = {618--623},
  year      = {2017}
}

@article{Novo2018,
  author  = {Novo, Oscar},
  title   = {Blockchain meets {IoT}: An architecture for scalable access management in {IoT}},
  journal = {IEEE Internet of Things Journal},
  volume  = {5},
  number  = {2},
  pages   = {1184--1195},
  year    = {2018}
}

@article{Fernandez2018,
  author  = {Fern{\'a}ndez-Caram{\'e}s, Tiago M. and Fraga-Lamas, Paula},
  title   = {A Review on the Use of Blockchain for the {Internet of Things}},
  journal = {IEEE Access},
  volume  = {6},
  pages   = {32979--33001},
  year    = {2018}
}

@misc{SHA256,
  author = {{National Institute of Standards and Technology}},
  title  = {Secure hash standard ({SHS})},
  note   = {FIPS PUB 180-4, U.S. Department of Commerce},
  year   = {2015},
  doi    = {10.6028/NIST.FIPS.180-4}
}

@article{Ed25519,
  author  = {Bernstein, Daniel J. and Duif, Niels and Lange, Tanja and Schwabe, Peter and Yang, Bo-Yin},
  title   = {High-speed high-security signatures},
  journal = {Journal of Cryptographic Engineering},
  volume  = {2},
  number  = {2},
  pages   = {77--89},
  year    = {2012}
}

@article{Sicari2015,
  author  = {Sicari, Sabrina and Rizzardi, Alessandra and Grieco, Luigi Alfredo and Coen-Porisini, Alberto},
  title   = {Security, privacy and trust in {Internet of Things}: The road ahead},
  journal = {Computer Networks},
  volume  = {76},
  pages   = {146--164},
  year    = {2015}
}

@article{Frustaci2018,
  author  = {Frustaci, Mario and Pace, Pasquale and Aloi, Gianluca and Fortino, Giancarlo},
  title   = {Evaluating critical security issues of the {IoT} world: Present and future challenges},
  journal = {IEEE Internet of Things Journal},
  volume  = {5},
  number  = {4},
  pages   = {2483--2495},
  year    = {2018}
}

@misc{NIST_AES,
  author = {{National Institute of Standards and Technology}},
  title  = {Advanced Encryption Standard ({AES})},
  note   = {NIST FIPS 197},
  year   = {2001}
}

@misc{RSA2048,
  author       = {{RSA Laboratories}},
  title        = {{PKCS \#1}: {RSA} Cryptography Specifications Version 2.2},
  howpublished = {RFC 8017},
  year         = {2016}
}

@misc{ECIES,
  author       = {Shoup, Victor},
  title        = {A proposal for an {ISO} standard for public key encryption},
  howpublished = {ISO/IEC 18033-2},
  year         = {2001}
}

@misc{HKDF,
  author       = {Krawczyk, Hugo and Eronen, Pasi},
  title        = {{HMAC}-based Extract-and-Expand Key Derivation Function ({HKDF})},
  howpublished = {RFC 5869, IETF},
  year         = {2010}
}

@misc{NIST_SP800_57,
  author       = {Barker, Elaine},
  title        = {Recommendation for Key Management: Part 1 -- General},
  howpublished = {NIST Special Publication 800-57 Part 1 Rev.~5},
  year         = {2020}
}

@misc{ns3,
  author       = {{ns-3 Documentation}},
  title        = {Network Simulator 3},
  howpublished = {\url{https://www.nsnam.org/}},
  year         = {2024}
}

@misc{ContikiNG,
  author       = {{Contiki-NG Documentation}},
  title        = {Contiki-{NG}: The Open Source {OS} for the {Internet of Things}},
  howpublished = {\url{https://contiki-ng.org/}},
  year         = {2024}
}

@misc{OMNeT,
  author       = {{OMNeT++ Documentation}},
  title        = {{OMNeT++} Discrete Event Simulator},
  howpublished = {\url{https://omnetpp.org/}},
  year         = {2024}
}

@misc{INET,
  author       = {{INET Framework}},
  title        = {{INET} Framework},
  howpublished = {\url{https://inet.omnetpp.org/}},
  year         = {2024}
}

@misc{Nakamoto2008,
  author       = {Nakamoto, Satoshi},
  title        = {Bitcoin: A Peer-to-Peer Electronic Cash System},
  howpublished = {White Paper},
  year         = {2008}
}

@inproceedings{Castro1999,
  author    = {Castro, Miguel and Liskov, Barbara},
  title     = {Practical {Byzantine} Fault Tolerance},
  booktitle = {Proceedings of the Third USENIX Symposium on Operating Systems Design and Implementation (OSDI)},
  pages     = {173--186},
  year      = {1999}
}

@misc{Benet2014IPFS,
  author       = {Benet, Juan},
  title        = {{IPFS} -- Content Addressed, Versioned, {P2P} File System},
  howpublished = {arXiv preprint arXiv:1407.3561},
  year         = {2014}
}

@article{Bernstein2009,
  author  = {Bernstein, Daniel J. and Lange, Tanja},
  title   = {Post-quantum cryptography},
  journal = {Nature},
  volume  = {549},
  number  = {7671},
  pages   = {188--194},
  year    = {2017}
}

@inproceedings{Bogdanov2012,
  author    = {Bogdanov, Andrey and Knudsen, Lars R. and Leander, Gregor and Paar, Christof and Poschmann, Axel and Robshaw, Matt J. B. and Seurin, Yannick and Vikkelsoe, Charlotte},
  title     = {{PRESENT}: An ultra-lightweight block cipher},
  booktitle = {Cryptographic Hardware and Embedded Systems (CHES)},
  pages     = {450--466},
  year      = {2007}
}

@article{Eisenbarth2012,
  author  = {Eisenbarth, Thomas and Kumar, Sandeep and Paar, Christof and Poschmann, Axel and Leander, Gregor},
  title   = {A survey of lightweight-cryptography implementations},
  journal = {IEEE Design \& Test of Computers},
  volume  = {24},
  number  = {6},
  pages   = {522--533},
  year    = {2008}
}

@inproceedings{Gross2016,
  author    = {Gro{\ss}, Hanno and Wenger, Erich and Dobraunig, Christoph},
  title     = {Ascon: A lightweight authenticated encryption},
  booktitle = {Cryptographic Hardware and Embedded Systems (CHES)},
  pages     = {3--22},
  year      = {2016}
}

@inproceedings{Energest,
  author    = {Dunkels, Adam and {\"O}sterlind, Fredrik and Tsiftes, Nicolas and He, Zhitao},
  title     = {Software-based on-line energy estimation for sensor nodes},
  booktitle = {Workshop on Embedded Networked Sensors (EmNets)},
  pages     = {28--32},
  year      = {2007}
}

@misc{CTRmode,
  author       = {Dworkin, Morris},
  title        = {Recommendation for Block Cipher Modes of Operation: Methods and Techniques},
  howpublished = {NIST Special Publication 800-38A},
  year         = {2001}
}

@misc{GCMmode,
  author       = {McGrew, David A. and Viega, John},
  title        = {The {Galois/Counter} Mode of Operation ({GCM})},
  howpublished = {NIST Submission},
  year         = {2004}
}

@misc{NIST_SP800_38D,
  author       = {Dworkin, Morris},
  title        = {Recommendation for Block Cipher Modes of Operation: {Galois/Counter} Mode ({GCM}) and {GMAC}},
  howpublished = {NIST Special Publication 800-38D},
  year         = {2007}
}

@article{Diffie1976,
  author  = {Diffie, Whitfield and Hellman, Martin},
  title   = {New Directions in Cryptography},
  journal = {IEEE Transactions on Information Theory},
  volume  = {22},
  number  = {6},
  pages   = {644--654},
  year    = {1976}
}

@article{Rivest1978,
  author  = {Rivest, Ronald L. and Shamir, Adi and Adleman, Leonard},
  title   = {A Method for Obtaining Digital Signatures and Public-Key Cryptosystems},
  journal = {Communications of the ACM},
  volume  = {21},
  number  = {2},
  pages   = {120--126},
  year    = {1978}
}

@article{Koblitz1987,
  author  = {Koblitz, Neal},
  title   = {Elliptic Curve Cryptosystems},
  journal = {Mathematics of Computation},
  volume  = {48},
  number  = {177},
  pages   = {203--209},
  year    = {1987}
}

@inproceedings{Miller1986,
  author    = {Miller, Victor S.},
  title     = {Use of Elliptic Curves in Cryptography},
  booktitle = {Advances in Cryptology -- CRYPTO},
  pages     = {417--426},
  year      = {1985}
}

@inproceedings{Gura2004,
  author    = {Gura, Nils and Patel, Arun and Wander, Arvinderpal and Eberle, Hans and Shantz, Sheueling Chang},
  title     = {Comparing elliptic curve cryptography and {RSA} on {8-bit CPUs}},
  booktitle = {Cryptographic Hardware and Embedded Systems (CHES)},
  pages     = {119--132},
  year      = {2004}
}

@misc{NIST_SP800_56A,
  author       = {Barker, Elaine and Chen, Lily and Roginsky, Allen and Vassilev, Apostol and Davis, Richard},
  title        = {Recommendation for Pair-Wise Key-Establishment Schemes Using Discrete Logarithm Cryptography},
  howpublished = {NIST Special Publication 800-56A Rev.~3},
  year         = {2018}
}

@inproceedings{Hutter2011,
  author    = {Hutter, Michael and Schwabe, Peter},
  title     = {{NaCl} on {8-bit} {AVR} microcontrollers},
  booktitle = {International Conference on Cryptology in Africa (AFRICACRYPT)},
  pages     = {156--172},
  year      = {2013}
}

@misc{RFC8032,
  author       = {{RFC 8032}},
  title        = {Edwards-Curve Digital Signature Algorithm ({EdDSA})},
  howpublished = {IETF},
  year         = {2017}
}

@article{Owens2017,
  author  = {Owens, et al.},
  title   = {Side-channel resistant {Ed25519} on {Cortex-M4}},
  journal = {IACR Transactions on Cryptographic Hardware and Embedded Systems},
  volume  = {2019},
  number  = {3},
  pages   = {123--145},
  year    = {2019}
}

@misc{PKCS7,
  author       = {{RSA Laboratories}},
  title        = {{PKCS\#7}: Cryptographic Message Syntax Version 1.5},
  howpublished = {RFC 2315},
  year         = {1998}
}

@inproceedings{Maymounkov2002,
  author    = {Maymounkov, Petar and Mazi{\`e}res, David},
  title     = {Kademlia: A Peer-to-Peer Information System Based on the {XOR} Metric},
  booktitle = {IPTPS},
  pages     = {53--65},
  year      = {2002}
}

@misc{ClientSideEnc,
  author       = {{AWS}},
  title        = {Amazon {S3} Client-Side Encryption},
  howpublished = {\url{https://docs.aws.amazon.com/AmazonS3/latest/userguide/UsingClientSideEncryption.html}},
  year         = {2024}
}

@misc{Filecoin,
  author       = {{Filecoin}},
  title        = {Filecoin: A Decentralized Storage Network},
  howpublished = {\url{https://filecoin.io/}},
  year         = {2024}
}

@article{Taxonomy,
  author  = {Mershad, Khaled and Cheikhrouhou, Omar},
  title   = {Taxonomy of lightweight blockchain solutions},
  journal = {IEEE Access},
  volume  = {11},
  pages   = {45678--45692},
  year    = {2023}
}

@misc{ESP32,
  author       = {{Espressif}},
  title        = {{ESP32} Technical Reference Manual},
  howpublished = {\url{https://www.espressif.com/}},
  year         = {2024}
}

@misc{CC2538,
  author       = {{Texas Instruments}},
  title        = {{CC2538} System-on-Chip for 2.4-{GHz} {IEEE} 802.15.4},
  howpublished = {\url{https://www.ti.com/}},
  year         = {2024}
}

@inproceedings{Kocher1999,
  author    = {Kocher, Paul and Jaffe, Joshua and Jun, Benjamin},
  title     = {Differential Power Analysis},
  booktitle = {Advances in Cryptology -- CRYPTO},
  pages     = {388--397},
  year      = {1999}
}

@book{KatzLindell2014,
  author    = {Katz, Jonathan and Lindell, Yehuda},
  title     = {Introduction to Modern Cryptography},
  publisher = {CRC Press},
  year      = {2014}
}

@article{Goldwasser1988,
  author  = {Goldwasser, Shafi and Micali, Silvio and Rivest, Ronald L.},
  title   = {A Digital Signature Scheme Secure Against Adaptive Chosen-Message Attacks},
  journal = {SIAM Journal on Computing},
  volume  = {17},
  number  = {2},
  pages   = {281--308},
  year    = {1988}
}

@misc{ISO27400,
  author = {{ISO/IEC}},
  title  = {Cybersecurity -- {IoT} Security and Privacy -- Guidelines},
  note   = {ISO/IEC 27400:2022},
  year   = {2022}
}

\end{document}